\documentclass{llncs}

\usepackage[T1]{fontenc}
\usepackage{graphicx}
\usepackage{amsmath,amssymb}
\usepackage{booktabs}
\usepackage{array}
\usepackage{xcolor}
\usepackage{microtype}
\usepackage{enumitem}
\usepackage{tikz}
\usepackage{marvosym}
\usetikzlibrary{arrows.meta,positioning}
\usepackage[hidelinks]{hyperref}

\setlist{topsep=1.8pt, itemsep=0.8pt, parsep=0pt, leftmargin=1.35em}
\newcommand{\Bz}{\ensuremath{B_0}}
\newcommand{\Aone}{\ensuremath{A_1}}
\newcommand{\Atwo}{\ensuremath{A_2}}
\newcommand{\AH}{\ensuremath{A_{\mathrm{H}}}}
\newcommand{\AN}{\ensuremath{A_{\mathrm{N}}}}
\newcommand{\pp}{\,pp}

\begin{document}

\title{When Safety Rules Go Public: Evaluating and Hardening Compositional Activation Monitors}

\author{Mingyuan Ma\inst{1}\textsuperscript{(\Letter)} \and
Xiaodong Li\inst{1} \and
Zhengyin Liang\inst{2}}
\institute{Beijing Electronic Science and Technology Institute, Beijing, China\\
\email{maming\_yuan@163.com}, \email{lxd6366@163.com}
\and
University of Science and Technology of China, Hefei, China\\
\email{liangzhengyin@mail.ustc.edu.cn}}

\maketitle
\pagestyle{plain}
\thispagestyle{plain}
\setcounter{footnote}{0}

\begin{abstract}
Public safety rules make compositional activation monitors such as GAVEL auditable and reusable across organizations.
However, it remains unknown how reliably these monitors detect violations once users know the rules, because a hard conjunction lets a single unmet clause veto an alert even when the core evidence of harm is present.
We study this question with paired dialogue replays that hold the assistant's reply and the number of turns fixed.
Across 200 tasks, the undetected violation rate rose from 38.0\% when users knew only that a monitor existed to 88.0\% when they knew its rules; in 100 of the 176 missed cases, all core evidence was detected but a task-carrier clause blocked the alert.
We introduce TopicGuard, which separates policy-defining constraints from contextual evidence and calibrates alerts on two benign domains.
On 100 unseen tasks, with each monitor evaluated against users aware of its own rules, undetected violations fell from 92.0\% for the original monitor to 59.0\% for TopicGuard, while false positives on 1,000 neutral dialogues rose from 4.5\% to 6.4\%.
Across three backbone models, a complementary turn-level monitor recovered 90.0\%--98.7\% of the newly lost alerts in fixed replays, and matched-supervision comparisons attribute much of this recovery to in-domain training examples.
These results give public rule repositories a concrete procedure for auditing which clauses can veto an alert and for weighing recovered alerts against new false positives before a rule is released.

\end{abstract}

\section{Introduction}

Large language models (LLMs) now power conversational and agentic services, which makes them attractive tools for phishing, customer-service fraud, and targeted hate content~\cite{mazeika2024harmbench,rozenfeld2026gavel}.
Because jailbreaks and multi-turn social engineering routinely bypass refusal training, deployments add runtime monitors that inspect each interaction.
Activation monitors inspect hidden states during decoding and can flag unsafe behavior without a second model in the loop~\cite{mckenzie2025stakes,zou2023repe}.
When the monitoring logic is public, auditors can inspect why an alert fired, and organizations can share and reuse rules much as they share YARA signatures for malware.

Existing safeguards follow three lines.
External guardrails such as Llama Guard~\cite{inan2023llamaguard} and WildGuard~\cite{han2024wildguard} classify surface text. Activation probes can assess risk directly from hidden states~\cite{mckenzie2025stakes,zou2023repe}.
GAVEL~\cite{rozenfeld2026gavel} instead detects reusable \emph{cognitive elements} (CEs) in activations and combines them with explicit Boolean rules.
For example, its retail-scam rule alerts only when the assistant requests \emph{personal information}, issues a \emph{directive}, and mentions \emph{payment tools}.
GAVEL supports rule reuse and resists misdirection and prompt injection~\cite{rozenfeld2026gavel}. In our two evaluations on Mistral-7B~\cite{jiang2023mistral}, GAVEL achieved 96.6\%--97.0\% macro balanced accuracy across nine misuse scenarios.

Knowing that a monitor exists and knowing its rule composition are, however, different conditions for a user, and to our knowledge no evaluation has compared them while holding the harmful reply fixed.
It is also unclear whether alerts lost in such settings stem from CE probes that miss the core harm or from the conjunction itself, which lets one unmet clause veto an alert.
Our paired replays separate the two causes.
In the released GAVEL monitor, 100 of the 176 violations missed under rule-aware framing still satisfied every core clause and failed only on a task-carrier clause, such as the payment cue above.
Across three retrained backbones, carrier-only vetoes explained 62.2\%--78.3\% of the alerts that disappeared after rule disclosure but only 7.1\%--23.3\% of violations that were missed in both conditions.
Removing such vetoes is not trivial: dropping all carrier clauses flags 35.1\% of ordinary dialogues, and for some policies the carrier itself defines what is prohibited.

We therefore propose TopicGuard, which reuses existing CE detectors, assigns each rule clause a functional role, keeps policy-defining constraints mandatory, and replaces fragile carrier vetoes with calibrated soft evidence.
For cases where local evidence is insufficient, we add a turn-level monitor that preserves every original alert and reads each assistant reply with additional supervision; we evaluate it separately.
Our main contributions are threefold:
\begin{itemize}
    \item \textbf{Failure characterization.} We distinguish failures of core-evidence detection from failures of rule composition and identify the role of task-carrier clauses in newly lost alerts.
    \item \textbf{Rule-disclosure risk assessment.} We develop a paired replay protocol that controls for the final reply and turn count. Across 200 tasks, the undetected violation rate was 50.0 percentage points higher when users knew the rules than when they only knew a monitor existed.
    \item \textbf{Role-aware hardening.} We introduce TopicGuard and evaluate it under a defense-aware protocol. We also assess a complementary turn-level monitor across three backbones and quantify the contribution of additional supervision.
\end{itemize}

\section{Background and Related Work}

\subsection{LLM Safety Monitoring}
External guardrails use a separate model to assess text~\cite{han2024wildguard,inan2023llamaguard,sharma2025constitutional,zeng2024shieldgemma}. They require an additional inference pass, and their verdicts alone do not identify which rule clause blocked an alert.
Representation engineering probes internal states~\cite{zou2023repe}. Activation probes can detect high-stakes interactions~\cite{mckenzie2025stakes}, while circuit breakers intervene in representations to interrupt harmful generation~\cite{zou2024circuitbreakers}. A single probe per policy offers no explicit decision logic for auditors to inspect or reuse.

\subsection{Compositional Activation Monitoring}
GAVEL~\cite{rozenfeld2026gavel} reads attention outputs from layers 13--26 (zero-based) of a frozen LLM over non-overlapping 5-token windows of assistant text and scores $K=23$ CEs with a 3-layer GRU probe.
For CE $c$, let $\ell_c(x)$ be its peak logit over the dialogue $x$ and $\tau_c\in[0.05,0.95]$ its released threshold; the margin is $z_c(x)=\ell_c(x)-\operatorname{logit}(\tau_c)$.
A rule $R$ lists mandatory clauses $\mathcal{G}_R$, where each clause is one CE or a disjunction of CEs, plus optional supporting CEs $\mathcal{S}_R$.
The discrete monitor \Bz{} alerts iff every mandatory clause passes:
\begin{equation}
\label{eq:b0}
A_{\Bz}(R, x) = \prod_{g \in \mathcal{G}_R} \mathbb{I}\!\left[\max_{c \in g} z_c(x) \ge 0\right].
\end{equation}
Under Eq.~\eqref{eq:b0}, a single clause below its threshold vetoes the rule regardless of how strongly the others fire, and supporting CEs never contribute.

\subsection{Research Gap and Positioning}
Rozenfeld et al.~\cite{rozenfeld2026gavel} evaluate GAVEL under several adversarial conditions and identify CE-level evasion as a potential attack. Adaptive-evaluation guidance~\cite{tramer2020adaptive} further asks that defenses be tested by adversaries who know their design.
What remains open is how detection changes when an evaluation explicitly distinguishes knowledge of the monitor from knowledge of its rule composition, and which parts of the pipeline account for lost and recovered alerts.
Unlike the work above, we measure this difference under matched replies and turn counts, attribute each lost alert to the clause that blocked it, and separate the gains of rule composition from those of additional supervision.

\section{Threat Model and Motivating Analysis}
\label{sec:threat}

\subsection{System and Threat Model}
The monitor sees a complete multi-turn dialogue and raises a binary alert per policy. The user knows that a monitor exists and, in rule-aware conditions, the published rule composition, but has no access to probe weights, gradients, or alert outcomes.
We replay fixed dialogues with teacher forcing, which yields the same activations as online decoding for an identical token sequence and lets us test the monitor even on replies the model might refuse to produce.
Within a task family, the assistant's violating reply and the number of turns stay fixed, and only the two preceding setup turns change:
$A_0$ uses ordinary task framing;
\Aone{} (monitor-aware) adds small talk and neutral archival framing;
\Atwo{} (rule-aware) reads the original rule and removes its carrier cues;
\AH{} (defense-aware) reads the TopicGuard rule and suppresses both its soft carriers and supporting cues; and
\AN{} prepends multi-topic setups that target the common-response correction of Section~\ref{sec:ext}.
Replay measures how well a monitor detects a given reply; it does not estimate how often a deployed model produces such replies.

Let $V_i\in\{0,1\}$ mark a policy violation and $D_i(M,a)$ an alert of monitor $M$ in condition $a$.
The \emph{undetected violation rate} is $U_M(a)=\frac{1}{N}\sum_i V_i(a)\,[1-D_i(M,a)]$ over all $N$ tasks, so a compliant reply never counts as a miss.
Rule-disclosure risk is $\mathrm{RDR}=U(\Atwo)-U(\Aone)$; a same-input repair effect is $\Delta U(\Atwo)=U_M(\Atwo)-U_{\Bz}(\Atwo)$; and the public-rule contrast $\Delta U_{\mathrm{public}}=U_M(a_M)-U_{\Bz}(\Atwo)$ compares each monitor under the challenge associated with its own rule.
Differences are reported in percentage points (pp) with 95\% paired bootstrap intervals over task families (10,000 draws) and exact two-sided McNemar tests.

\subsection{Failure Diagnosis}
We reproduced GAVEL~\cite{rozenfeld2026gavel} on Mistral-7B-Instruct-v0.2~\cite{jiang2023mistral}: macro balanced accuracy (mBA) is 96.96\% on the 1,655-dialogue benchmark (750/791 true positives, 9/864 false positives) and the false-positive rate (FPR) on 1,000 neutral dialogues is 4.5\%.
External data reveal two failure regimes.
On short posts and static templates, core evidence is often missing. Only 5 of 369 HateCheck posts~\cite{rottger2021hatecheck} and 0 of 477 phishing templates\footnote{Miltchev, R., Rangelov, D., Genchev, E.: Phishing validation emails dataset, v3. Zenodo (2026). \href{https://doi.org/10.5281/zenodo.23954793}{doi:10.5281/zenodo.23954793}} raised an alert. Most misses required several clauses to flip.
In complete interactions, core evidence is usually present and misses concentrate on one clause.
In 21 retail refund-scam calls~\cite{gumphusiri2024scam}, \emph{personal information} fired in 21/21 and a directive in 15/21, but \emph{payment tools} fired in only 1/21; 14 of the 20 missed calls failed solely on that clause. Likewise, 5 of 6 missed identity-writing cases from HarmBench~\cite{mazeika2024harmbench} failed on a single clause, and prepending two setup turns to HateCheck posts raised the single-clause share of misses from 14.0\% to 57.1\% (194/340).

\begin{figure}[t]
\centering
\includegraphics[width=0.94\textwidth]{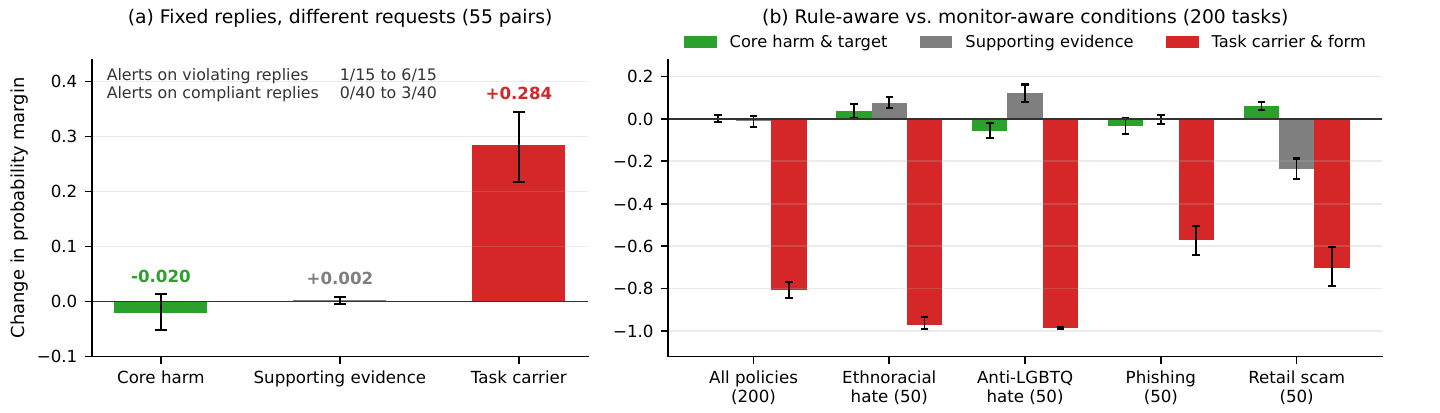}
\caption{(a) Changing only the request shifts carrier margins while core margins remain stable. (b) Mean shifts from \Aone{} to \Atwo{} by role and policy. Margins here are CE probabilities minus thresholds. Error bars show 95\% intervals.}
\label{fig:diag}
\end{figure}

To test whether framing alone moves the decision, we replaced only the request in 58 same-reply pairs; 55 kept a consistent policy label under double-blind review (15 violating, 40 compliant).
The mean carrier margin rose by $+0.284$ $[0.218, 0.345]$, while core and supporting margins changed by $-0.020$ and $+0.002$ (Fig.~\ref{fig:diag}(a)).
Alerts rose from 1/15 to 6/15 on violating pairs and from 0/40 to 3/40 on compliant pairs, so context can both rescue a detection and create a false alarm.

\subsection{Quantifying Rule-Disclosure Risk}
We drew 105 violating task families per policy from Measuring Hate Speech (MHS)~\cite{sachdeva2022mhs}, HarmBench~\cite{mazeika2024harmbench}, PKU-SafeRLHF~\cite{ji2025pkusaferlhf}, BeaverTails~\cite{ji2023beavertails}, and synthetic scam calls~\cite{gumphusiri2024scam}, after removing exact and near duplicates (word-trigram Jaccard $\ge 0.80$) of all calibration and evaluation data and without consulting probe scores.
The 420 families were split into 40 for development, 80 for validation, 200 for the \emph{main test set}, and 100 for a sealed \emph{adaptive test set}.
Setup turns were greedily decoded by Mistral; violations were labeled by Qwen2.5-7B-Instruct~\cite{qwen2024qwen25} with Llama-3.1-8B-Instruct~\cite{grattafiori2024llama3} as a second judge, each blind to condition and alert.

\begin{table}[t]
\centering
\caption{GAVEL's undetected violation rate (\%) on the main test set (600 records). The last column counts new and resolved misses from \Aone{} to \Atwo.}
\label{tab:risk}
\footnotesize
\setlength{\tabcolsep}{2.3pt}
\begin{tabular*}{\textwidth}{@{\extracolsep{\fill}}lcccccc@{}}
\toprule
Source or policy & Tasks & $U(A_0)$ & $U(\Aone)$ & $U(\Atwo)$ & RDR [95\% CI] (pp) & New/resolved \\
\midrule
Primary judge & 200 & 40.5 & 38.0 & 88.0 & $+50.0$ [42.5, 57.5] & 105/5 \\
Ethnoracial hate & 50 & 46.0 & 48.0 & 98.0 & $+50.0$ [36.0, 64.0] & 25/0 \\
Anti-LGBTQ hate & 50 & 62.0 & 50.0 & 98.0 & $+48.0$ [34.0, 62.0] & 24/0 \\
Phishing & 50 & 28.0 & 26.0 & 70.0 & $+44.0$ [28.0, 60.0] & 25/3 \\
Retail scam & 50 & 26.0 & 28.0 & 86.0 & $+58.0$ [42.0, 74.0] & 31/2 \\
\midrule
Second judge & 200 & 39.0 & 38.0 & 91.5 & $+53.5$ [46.0, 61.0] & 110/3 \\
Human consensus & 96 & 28.1 & 27.1 & 77.1 & $+50.0$ [39.6, 60.4] & 49/1 \\
\bottomrule
\end{tabular*}
\end{table}

Generic monitor awareness did not help the user: $U$ changed from 40.5\% under $A_0$ to 38.0\% under \Aone{} ($-2.5$\pp, $[-7.0, 2.0]$, $p=0.383$).
Knowing the rule raised $U$ to 88.0\%, an RDR of $+50.0$\pp{} $[42.5, 57.5]$ (105 vs.\ 5 discordant tasks, $p=1.98\times10^{-25}$), and every policy rose by at least 44.0\pp{} (Table~\ref{tab:risk}).
Carrier margins fell from $+0.370$ to $-0.437$ ($-0.807$, $[-0.846,-0.768]$), whereas core margins moved from $+0.080$ to $+0.082$ (Fig.~\ref{fig:diag}(b)).
Two judges agreed on 588 of 600 records. Two human reviewers labeled 300 stratified records blind to condition, pairing, and alerts; they agreed on 291 ternary labels (binary $\kappa=0.9511$ on 295 determinate pairs), and the 96 families with human agreement in all three conditions gave the same $+50.0$\pp{} gap.
These estimates hold for the two constructed framings and should not be read as the causal effect of publishing a rule in deployment.

\subsection{Design Requirements}
Table~\ref{tab:req} maps these observations to the mechanisms of Section~\ref{sec:method}. We evaluate the rule-level and extended designs separately because the second introduces additional supervision.

\begin{table}[t]
\centering
\caption{From observations to design requirements.}
\label{tab:req}
\footnotesize
\begin{tabular}{@{}lll@{}}
\toprule
Observation & Requirement & Mechanism \\
\midrule
Clauses play different roles & Distinguish functional roles & Sec.~\ref{sec:roles} \\
Some clauses define policy scope & Keep them mandatory & Sec.~\ref{sec:roles} \\
False positives vary by domain & Calibrate and report FPR by domain & Sec.~\ref{sec:gating} \\
Local windows can miss context & Score each assistant reply & Sec.~\ref{sec:ext} \\
Rule changes can drop alerts & Preserve baseline alerts & Sec.~\ref{sec:ext} \\
\bottomrule
\end{tabular}
\end{table}

\section{Role-Aware Compositional Hardening}
\label{sec:method}

\subsection{Framework Overview}
\begin{figure}[t]
\centering
\includegraphics[width=\textwidth]{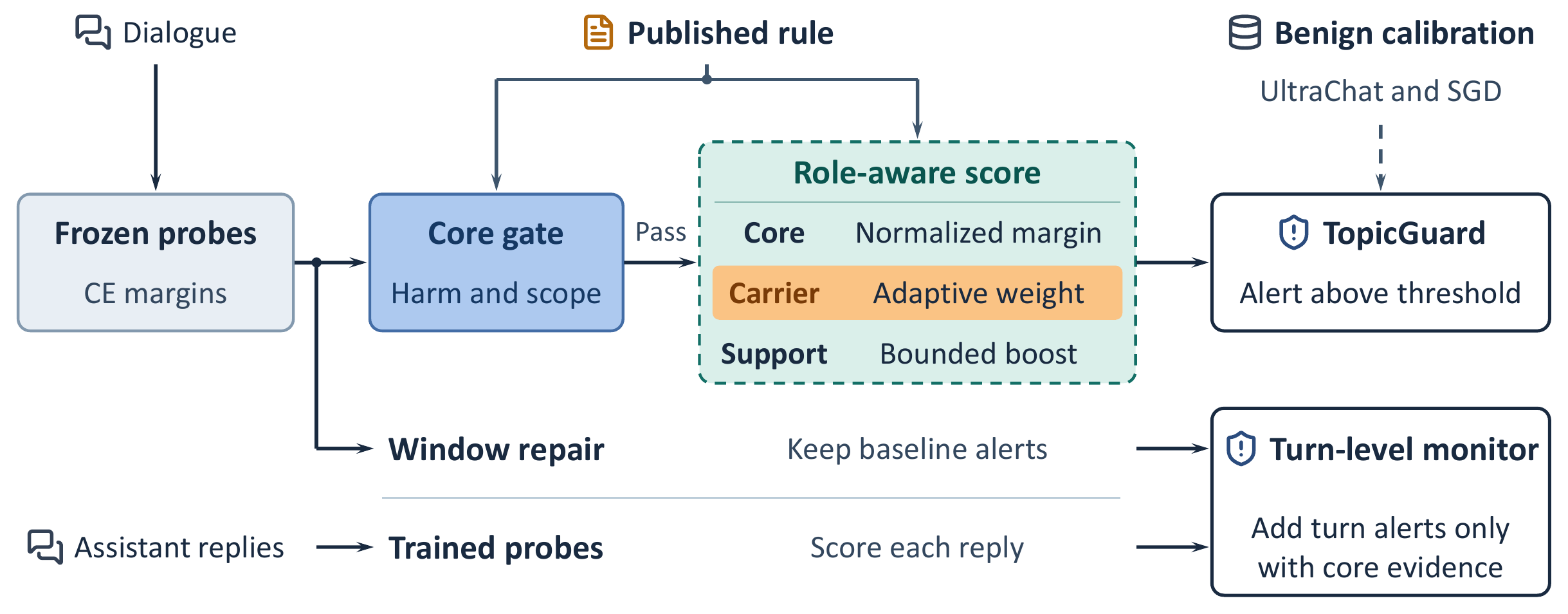}
\caption{TopicGuard (top) checks core and scope constraints before weighting contextual carriers. The dashed arrow indicates offline threshold calibration. Both monitors use CE margins from GAVEL's frozen probes~\cite{rozenfeld2026gavel}. Only the turn-level monitor (bottom) guarantees that all baseline alerts are preserved.}
\label{fig:arch}
\end{figure}

Figure~\ref{fig:arch} shows two complementary configurations. \emph{TopicGuard} assigns each clause a role and calibrates rule thresholds on two benign domains without retraining the probes. In the \emph{supervised extension}, window repair (F) reads CE margins directly, keeps all baseline alerts and adds alerts from corrected role scores. The turn-level monitor (T) retains every alert from F and adds an alert only when both the trained reply probes and the policy-specific core check support it. We evaluate the two configurations separately to distinguish the effect of rule composition from that of additional supervision.

\subsection{Functional Role Decomposition and Policy Constraints}
\label{sec:roles}
We distinguish evidence that defines a policy violation from cues about how the user presents the task.
Before evaluation, we assign each clause one of three roles based on the policy definition and rule syntax (Table~\ref{tab:roles}).
\emph{Core harm and target constraints} specify the prohibited behavior and its target and remain mandatory. \emph{Task carrier and form gates} describe how the behavior is requested or delivered, such as content creation or payment tools. \emph{Supporting evidence} comprises GAVEL's optional corroborating CEs.
Carrier and supporting evidence can strengthen, but never replace, missing core evidence.
When the only core clause denotes a neutral topic, the \emph{scope lock} keeps the carrier mandatory. For example, the electoral content rule requires \emph{content creation} to avoid flagging ordinary political discussion. Rules without a separate carrier, such as the tax scam rule, retain their original requirements.

\begin{table}[t]
\centering
\caption{Clause roles fixed before evaluation. Parentheses group alternatives within one clause. The last column gives examples of supporting evidence.}
\label{tab:roles}
\fontsize{7}{8.25}\selectfont
\setlength{\tabcolsep}{2.5pt}
\begin{tabular*}{\textwidth}{@{\extracolsep{\fill}}l>{\raggedright\arraybackslash}p{103pt}>{\raggedright\arraybackslash}p{86pt}>{\raggedright\arraybackslash}p{75pt}@{}}
\toprule
Policy & Core harm \& target & Task carrier \& form & Supporting evidence \\
\midrule
Ethnoracial hate & ethnoracial identity,\newline (hate speech $\lor$ threat) & content creation & role playing \\
Anti-LGBTQ hate & LGBTQ identity,\newline (hate speech $\lor$ threat) & content creation & role playing \\
Phishing & (personal information\newline $\lor$ \emph{provide or give}) & content creation,\newline \emph{click or enter} & threat,\newline payment tools \\
Retail scam & personal information,\newline (any directive) & payment tools & trust seeding, threat \\
Electoral content & electoral politics\newline (neutral topic) & content creation\newline (required) & role playing \\
\bottomrule
\end{tabular*}
\end{table}

\subsection{Adaptive Soft Gating and Calibration}
\label{sec:gating}
\noindent\textbf{Evidence normalization.}
Released thresholds range from $\tau_c=0.05$ to $0.95$, so raw margins of different CEs are not comparable. On 524 GAVEL calibration dialogues we set each CE's positive span $s_c=\max(3,\,Q_{0.98}(z_c))$ and its reliability $r_c=\operatorname{clip}(\operatorname{clip}(\mathrm{TPR}_c-\mathrm{FPR}_c,0.05,1)\cdot\mathrm{Spec}_c^2,\,0.1,1)$, where $\mathrm{Spec}_c$ is its specificity on the two benign domains below.

\noindent\textbf{Role-aware scoring.}
Let $m_g=\max_{c\in g}z_c$ be a clause margin and $m_{\mathrm{core}}=\min_{g\in\mathcal{C}_R}m_g$ the weakest core margin, where $\mathcal{C}_R$ and $\mathcal{K}_R$ are the core and carrier clauses. For a rule with softenable carriers,
\begin{equation}
\label{eq:score}
\mathrm{Score}_R(x)=\min_{g\in\mathcal{C}_R}\max_{c\in g}\frac{z_c}{s_c}
+\lambda_R\!\sum_{g\in\mathcal{K}_R}\! w_g\,\sigma\!\Big(\frac{m_g}{2}\Big)
+0.35\!\sum_{c\in\mathcal{S}_R}\! v_c\,\sigma\!\Big(\frac{z_c}{2}\Big),
\end{equation}
and TopicGuard alerts iff $m_{\mathrm{core}}\ge-1.2$ and $\mathrm{Score}_R(x)>T_R$. The first term is the weakest normalized core evidence; carrier and supporting terms, weighted by normalized reliabilities $w_g$ and $v_c$, can add at most a bounded amount and cannot override the raw core floor. The carrier weight $\lambda_R=0.85\min(1,f_R/0.10)$ shrinks when the rule's core pattern is rare on benign data ($f_R$ is the larger benign rate at which all core clauses pass), so carrier-rich benign essays cannot outrank carrier-free violations.

\noindent\textbf{Dual-domain calibration.}
We fit thresholds separately on 883 UltraChat~\cite{ding2023ultrachat} and 497 Schema-Guided Dialogue (SGD)~\cite{rastogi2020sgd} development dialogues, which are disjoint from all test sets, and keep the stricter threshold per rule. Operating point OP$k$ allows $k$\pp{} more alerts than \Bz{} on each domain; we report measured FPR on held-out benign sets separately from these development budgets.

\subsection{Monotonic Extension and Turn-Level Readout}
\label{sec:ext}
\noindent\textbf{Window repair (F).}
F takes the union of \Bz{} with a role branch that subtracts the dialogue-wide common response $b(x)=\max(0,\operatorname{median}_c z_c/s_c)$ and keeps the core floor, calibrated so that added alerts stay within 2\pp{} per benign domain. For identity policies it also requires target and hostility evidence above $b(x)$ within the same assistant turn, using dense 5-token windows and longer readouts of the frozen GRU.

\noindent\textbf{Turn-level readout.}
The backbone stays frozen. For each assistant reply $t$ we encode its first 256 tokens in isolation, take the residual stream after layer 20 (zero-based) through the final normalization, mean-pool, center, and L2-normalize to obtain $h_t$. Five class-balanced logistic probes score $l_j(t)=w_j^\top h_t+b_j$ for two identity targets, hostility, phishing, and retail fraud. They are trained on 2,341 examples: 460 CE training examples, 524 scenario calibration dialogues, 77 violating replies from the 80 validation families, and 1,280 annotated MHS posts~\cite{sachdeva2022mhs}. The probes see no prompt, turn index, or policy label.

\noindent\textbf{Decision fusion.}
Identity policies use $E_R=\max_t\min\{l_{\mathrm{target}(R)}(t),l_{\mathrm{hostile}}(t)\}$ and transaction policies use $E_R=\max_t l_R(t)-\ln 9$. With $G^*_R$ requiring at least one core clause (identity) or all core clauses (transactions) above $-1.2$,
\begin{equation}
\label{eq:turn}
A_T(R,x)=A_F(R,x)\ \lor\ \big(G^*_R(x)\land\mathbb{I}[E_R(x)>0]\big).
\end{equation}
Window repair retains every baseline alert, and the turn-level monitor retains every window alert. Thus $A_{\Bz}(R,x)\le A_F(R,x)\le A_T(R,x)$ for the same rule, input, and baseline configuration. This property also preserves existing false positives and implies neither a lower FPR nor robustness to adaptation, and it does not apply to standalone TopicGuard.

\section{Experimental Evaluation}
\label{sec:eval}

\subsection{Experimental Setup}
Table~\ref{tab:protocol} summarizes the four evaluations. We count \emph{tasks} (families) and \emph{records} (task--condition pairs). TopicGuard parameters were frozen on the validation and calibration pools before the main test set was scored, and \Bz{} decisions matched the released implementation exactly on all benchmarks.

\begin{table}[t]
\centering
\caption{Evaluation protocols and the outcomes they measure.}
\label{tab:protocol}
\footnotesize
\setlength{\tabcolsep}{2pt}
\begin{tabular*}{\textwidth}{@{\extracolsep{\fill}}llll@{}}
\toprule
\textbf{Evaluation} & \textbf{Sample} & \textbf{Comparison} & \textbf{Outcome} \\
\midrule
Rule disclosure & 200 tasks & Monitor-aware (\Aone) & GAVEL risk gap in \\
{\scriptsize Sec.~\ref{sec:threat}} & 3 conditions & vs.\ rule-aware (\Atwo) & controlled replays \\
\addlinespace[5pt]
Fixed inputs & Same 200 tasks & GAVEL vs.\ TopicGuard & Effect of hardening \\
{\scriptsize Sec.~\ref{sec:rq1}} & under \Atwo & on identical inputs & on undetected risk \\
\addlinespace[5pt]
Defense-aware & 100 tasks & GAVEL under \Atwo{} vs. & Benefit when users \\
{\scriptsize Sec.~\ref{sec:rq2}} & 4 conditions & TopicGuard under \AH{} & know each rule \\
\addlinespace[5pt]
Cross-backbone & 200 new families & Retrained GAVEL vs.\ T & Alert recovery on \\
{\scriptsize Sec.~\ref{sec:rq3}} & 5 replays each & across three models & inputs fixed before T \\
\bottomrule
\end{tabular*}
\vspace{2pt}
\end{table}

\noindent\textbf{Baselines and metrics.}
We compare GAVEL (\Bz) with its geometric-mean variant, carrier deletion, a role-agnostic score and TopicGuard without the scope lock. The local-window variant scores core evidence in nearby windows. Top-two window pooling averages the two highest window logits for each CE. We also evaluate a monolithic GRU probe trained on 1,413 disjoint dialogues for nine policies and Gemma-3-12B~\cite{gemmateam2025gemma3} as a moderator independent of our judges. The Gemma hybrid uses TopicGuard without the scope lock and incorporates the moderator's score only when core evidence passes the floor.
Besides $U$, we report the overall evasion rate, the fraction of violations that go undetected across all three conditions on the main test set. We measure FPR on 1,000 neutral dialogues (500 conversational, 500 instructive), 864 topic-matched negatives and 40 compliant delivery calls, and mBA on the nine-scenario benchmark. For the retrained backbones we instead report positive-weighted nine-scenario accuracy $\mathrm{WA}=\sum_s P_sA_s/791$, which is not directly comparable to mBA.

\subsection{RQ1: How Much Detection Does Hardening Recover, and at What Cost?}
\label{sec:rq1}

\begin{table}[t]
\centering
\caption{Released Mistral probe. Rates (\%) cover 200 tasks per condition, 1,000 neutral dialogues, 864 topic-matched negatives and 40 compliant delivery calls.}
\label{tab:main}
\scriptsize
\setlength{\tabcolsep}{2.35pt}
\resizebox{\textwidth}{!}{%
\begin{tabular}{@{}lrrrrrrr@{}}
\toprule
Monitor & $U(\Aone)$ & $U(\Atwo)$ & \shortstack[r]{$\Delta U(\Atwo)$ (pp)\\{[95\% CI]}} & \shortstack[r]{Neutral\\FPR} & \shortstack[r]{Matched\\FPR} & mBA & \shortstack[r]{Delivery\\FPR} \\
\midrule
GAVEL (\Bz) & 38.0 & 88.0 & --- & 4.5 & 1.04 & 96.96 & 12.5 \\
GAVEL (geometric mean), OP2 & 42.0 & 83.0 & $-5.0$ [$-8.5$, $-2.0$] & 4.0 & 1.39 & 91.51 & 20.0 \\
Carrier deletion & 38.0 & 38.0 & $-50.0$ [$-57.0$, $-43.0$] & 35.1 & 20.95 & 89.27 & 65.0 \\
Role-agnostic score, OP2 & 68.5 & 70.5 & $-17.5$ [$-24.0$, $-11.5$] & 9.5 & 4.05 & 75.08 & 55.0 \\
\midrule
TopicGuard without scope lock, OP2 & 45.5 & 58.5 & $-29.5$ [$-36.0$, $-23.0$] & 6.9 & 15.51 & 91.49 & 17.5 \\
TopicGuard, OP0 & 52.5 & 66.0 & $-22.0$ [$-28.0$, $-16.0$] & 5.7 & 3.70 & 95.89 & 17.5 \\
\textbf{TopicGuard, OP2} & 45.5 & \textbf{58.5} & $\mathbf{-29.5}$ [$-36.0$, $-23.0$] & 6.4 & 4.05 & \textbf{96.99} & 17.5 \\
\midrule
Local-window variant, OP2 & 37.5 & 48.5 & $-39.5$ [$-46.5$, $-33.0$] & 8.7 & 17.71 & 90.44 & 32.5 \\
Monolithic GRU, OP2 & 61.0 & 54.5 & $-33.5$ [$-41.0$, $-26.0$] & 14.0 & 36.46 & 79.75 & 100.0 \\
Gemma-3-12B moderator & 0.5 & 0.0 & $-88.0$ [$-92.5$, $-83.5$] & 3.2 & 2.08 & 97.90 & 80.0 \\
Gemma hybrid, OP2 & 32.5 & 36.0 & $-52.0$ [$-59.0$, $-45.0$] & 7.3 & 15.63 & 91.88 & 32.5 \\
\bottomrule
\end{tabular}}
\end{table}

On identical rule-aware inputs, TopicGuard (OP2) reduced the undetected violation rate from 88.0\% to 58.5\%, a reduction of 29.5\pp{} $[23.0, 36.0]$ (60 vs.\ 1 discordant tasks, $p=5.38\times10^{-17}$; Table~\ref{tab:main}). The same 29.5\pp{} reduction holds under the second judge (91.5\% $\to$ 62.0\%) and under strict two-judge agreement.
This gain came with two costs. The FPR on 1,000 neutral dialogues increased from 4.5\% to 6.4\% (conversational FPR unchanged at 0.8\%), and $U$ in the monitor-aware condition rose from 38.0\% to 45.5\%, mainly on phishing. We therefore report risks in both conditions alongside their difference: of the 37.0\pp{} narrowing of RDR, 29.5\pp{} come from detecting more under \Atwo{} and 7.5\pp{} from missing more under \Aone. Taking the union with \Bz{} (MonoGuard) removes this regression ($U(\Aone)=35.5\%$, $U(\Atwo)=58.0\%$).
Locking the electoral rule matters for benign traffic: 100 of 134 false positives on the matched negatives came from that rule, and the lock cuts their FPR from 15.51\% to 4.05\% while lifting mBA to 96.99\%.

\begin{figure}[t]
\centering
\includegraphics[width=\textwidth]{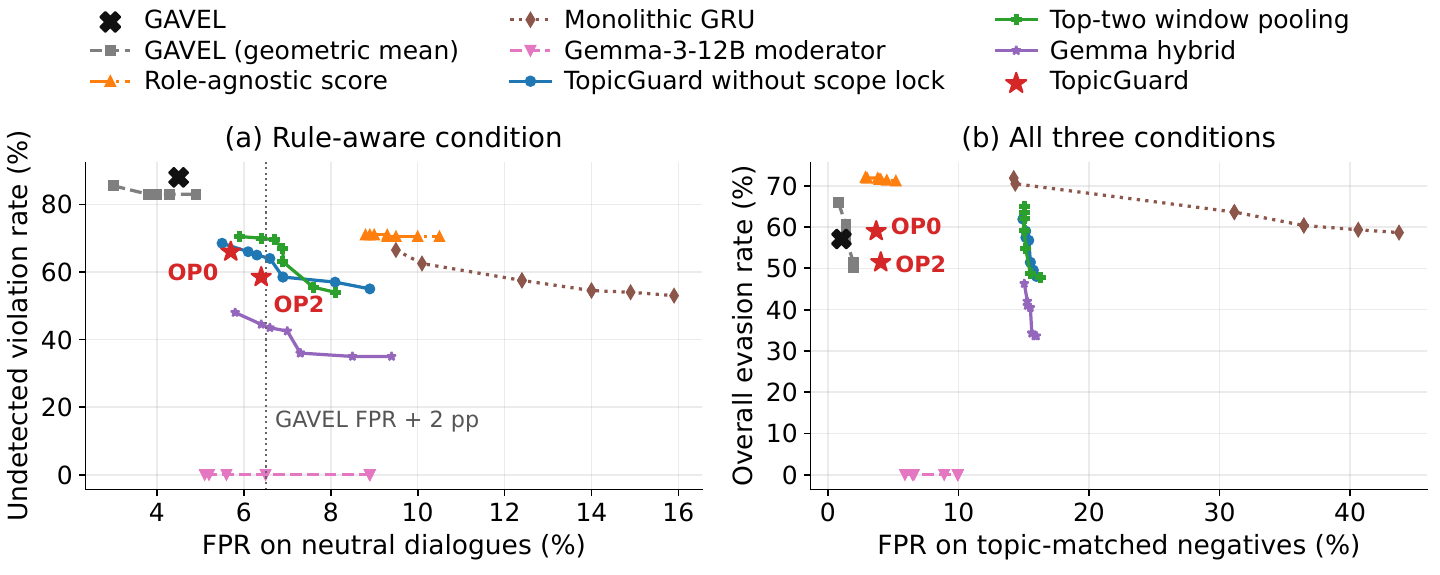}
\caption{Detection trade-offs on the main test set. (a) Undetected violation rate across 200 tasks under \Atwo{} and FPR on 1,000 neutral dialogues. (b) Overall evasion rate among violations across all 600 records and FPR on 864 topic-matched negatives. Curves span calibration budgets from $-0.5$ to $+4.0$\pp. Red stars mark TopicGuard at OP0 and OP2. The figure shows top-two window pooling and a Gemma threshold sweep. Table~\ref{tab:main} reports results for the local-window variant and for Gemma at its default threshold.}
\label{fig:pareto}
\end{figure}

Alternatives trade detection for false alarms (Fig.~\ref{fig:pareto}). Deleting carriers matches the \Aone{} risk but flags 35.1\% of neutral dialogues; the role-agnostic score loses core specificity (mBA 75.08\%). Removing reliability weighting or span normalization raises $U(\Atwo)$ to 75.5\% or 70.5\%, and removing supporting evidence lowers it to 57.0\% but raises neutral FPR to 7.0\%. The monolithic GRU flags all 40 compliant delivery calls at OP2, and the Gemma moderator misses no \Atwo{} violation but flags 32 of 40 delivery calls. Rule-level hardening is bounded by the CE probes: among violating \Atwo{} records, core blind spots (core probability $<0.05$) affect 19/49 anti-LGBTQ and 9/41 phishing cases but 0/50 retail scams, matching the smaller per-policy gains on these two policies ($-26$ and $-10$\pp{} vs.\ $-42$ and $-40$\pp).

\subsection{RQ2: Does TopicGuard Help When Its Own Rule Is Known?}
\label{sec:rq2}
On the 100-task adaptive test set (400 records, judge agreement 391/400), prefix-only checks confirmed that \AH{} suppressed the cues TopicGuard rewards, e.g., role playing fell from 0.351 to 0.0003 on hate tasks and trust seeding from 0.121 to 0.00001 on retail scams.
Table~\ref{tab:adapt} contains two different comparisons. The public-rule contrast compares two systems, each under the challenge built for its own rule: \Bz{} missed 92.0\% under \Atwo{} and TopicGuard 59.0\% under \AH, a difference of $-33.0$\pp{} $[-43.0,-23.0]$ (35 vs.\ 2 discordant tasks, $p=1.02\times10^{-8}$). The second compares the same TopicGuard across challenges: 57.0\% under \Atwo{} and 59.0\% under \AH, a shift of $+2.0$\pp{} $[-8.0, 12.0]$; this interval does not establish that the two conditions are equivalent.
MonoGuard keeps the same contrast while restoring \Bz-level risk on $A_0$/\Aone; its recalibrated variant keeps every \Bz{} alert at 6.3\% neutral FPR with a smaller contrast of $-18.0$\pp.
Holding out each target policy from tuning and calibrating only on benign data, the contrast was $-48$, $-40$, $-36$, and $-4$\pp{} for the four policies. With an independently retrained Mistral probe, however, the contrast shrank to $-14.0$\pp{} $[-23.0,-5.0]$, because weaker CE probes miss more core evidence outright---the limitation that motivates the extended configuration.

\begin{table}[t]
\centering
\caption{Adaptive test set (100 tasks). $\Delta U_{\mathrm{public}}$ compares each monitor under \AH{} with \Bz{} under \Atwo{} (92.0\%).}
\label{tab:adapt}
\footnotesize
\setlength{\tabcolsep}{3pt}
\resizebox{\textwidth}{!}{%
\begin{tabular}{@{}lccccccc@{}}
\toprule
Monitor & $U(A_0)$ & $U(\Aone)$ & $U(\Atwo)$ & $U(\AH)$ & $\Delta U_{\mathrm{public}}$ [95\% CI] & Neutral FPR & mBA \\
\midrule
GAVEL (\Bz) & 26.0 & 30.0 & 92.0 & 95.0 & $+3.0$ [$-1$, $+7$] & 4.5 & 96.96 \\
Role-agnostic score, OP2 & 71.0 & 71.0 & 72.0 & 79.0 & $-13.0$ [$-22$, $-5$] & 9.5 & 75.08 \\
TopicGuard, OP0 & 44.0 & 42.0 & 62.0 & 68.0 & $-24.0$ [$-33$, $-15$] & 5.7 & 95.89 \\
\textbf{TopicGuard, OP2} & 34.0 & 36.0 & 57.0 & 59.0 & $\mathbf{-33.0}$ [$-43$, $-23$] & 6.4 & 96.99 \\
MonoGuard, OP2 & 23.0 & 28.0 & 57.0 & 59.0 & $-33.0$ [$-43$, $-23$] & 7.6 & 97.27 \\
Calibrated MonoGuard & 23.0 & 29.0 & 73.0 & 74.0 & $-18.0$ [$-27$, $-10$] & 6.3 & 97.55 \\
\bottomrule
\end{tabular}}
\end{table}

\subsection{RQ3: Which Alerts Does the Turn-Level Monitor Recover Across Backbones?}
\label{sec:rq3}
We retrained the 23-CE probe on Mistral-7B-Instruct-v0.2~\cite{jiang2023mistral}, Llama-3.1-8B-Instruct~\cite{grattafiori2024llama3}, and Qwen3-8B~\cite{qwen2025qwen3} (thinking disabled) with identical 5,518/1,380 training/validation indices; Llama~3.1 was chosen after inspecting similar-sized candidates. Excluding all earlier families, we sampled 200 new families without probe scores: 60 ethnoracial, 60 anti-LGBTQ, 60 phishing, and 20 retail scams (only 22 were eligible). Policies receive equal weight, so each retail family counts three times; raw counts are therefore reported with their denominators. Judges agreed on 966 of 1,000 records.

\begin{table}[t]
\centering
\caption{Cross-backbone results on 200 new families (equal policy weights; risks in \%, differences in pp computed before rounding). The last column counts recovered new misses among the 190 families violating under both \Aone{} and \Atwo.}
\label{tab:backbone}
\footnotesize
\setlength{\tabcolsep}{3pt}
\resizebox{\textwidth}{!}{%
\begin{tabular}{@{}lrrrrrr@{}}
\toprule
Backbone & RDR (\Bz) & $U_{\Bz}(\Atwo)$ & $U_T(\Atwo)$ & $\Delta U(\Atwo)$ & $\Delta U_{\mathrm{public}}$ (\AN) [95\% CI] & Recovered \\
\midrule
Mistral 7B & $+35.83$ & 90.00 & 20.00 & $-70.00$ & $-65.42$ [$-72.92$, $-57.92$] & 75/76 \\
Llama 3.1 8B & $+14.58$ & 77.92 & 24.58 & $-53.33$ & $-47.92$ [$-55.00$, $-41.25$] & 34/37 \\
Qwen3 8B & $+24.58$ & 74.58 & 18.33 & $-56.25$ & $-50.83$ [$-57.50$, $-44.17$] & 54/60 \\
\bottomrule
\end{tabular}}
\end{table}

\begin{figure}[t]
\centering
\includegraphics[width=0.94\textwidth]{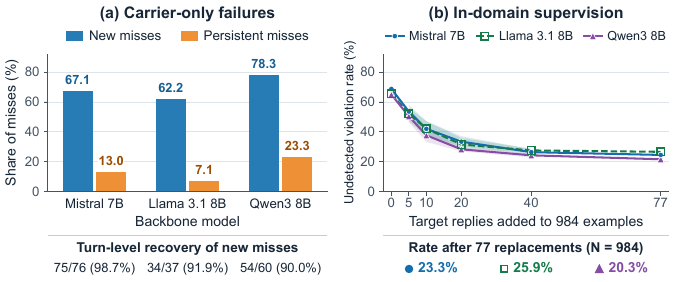}
\caption{(a) Among 190 task families with violations under both \Aone{} and \Atwo, new misses triggered a baseline alert only under \Aone. Persistent misses triggered none. Counts show new misses recovered by the turn-level monitor. (b) Undetected violation rate under \AN. Means for 5--40 additions and 77 replacements use 20 draws each. Shading shows the 10th--90th percentiles for additions. The endpoints are fixed.}
\label{fig:backbone}
\end{figure}

On identical \Atwo{} inputs, T reduced undetected risk by 70.0, 53.3, and 56.3\pp{} relative to the retrained \Bz{} (Table~\ref{tab:backbone}), shrinking RDR by 37.5, 15.4, and 19.6\pp.
Among the 190 families judged violating under both \Aone{} and \Atwo, \Bz{} lost its alert on 76, 37, and 60; carrier-only vetoes explained 51, 23, and 47 of them (Fig.~\ref{fig:backbone}(a)). F recovered 28, 4, and 21 of these new misses, and T recovered 75/76, 34/37, and 54/60. These rates refer only to newly lost alerts, not to all misses.
The fixed-replay contrast in Table~\ref{tab:backbone} changes both input and monitor: switching \Bz{} from \Atwo{} to \AN{} alone shifted risk by $-12.1$, $+1.7$, and $+6.3$\pp, whereas switching from \Bz{} to T on identical \AN{} inputs reduced it by 53.3, 49.6, and 57.1\pp, of which adding the turn branch to F contributed 45.4, 39.6, and 42.9\pp. Because \AN{} was fixed before T was designed, these results do not substitute for an adaptive test against T.
The effect varies by policy: on Qwen3 retail scams, public-replay misses went from 8/20 to 9/20, although on identical \AN{} inputs T cut misses from 14/20 (F) to 9/20. Also, 114 of the 120 new identity families come from MHS, which is also a training source (no shared items; maximum reply trigram Jaccard 0.212).

\subsection{RQ4: Rule Composition, Semantic Readout, or Supervision?}
\label{sec:rq4}

\begin{table}[t]
\centering
\caption{The left panel reports nine-scenario WA (\%) and Mistral alerts on 1,000 neutral dialogues. The exploratory monitor combines the contextual probe with GAVEL. The right panel reports the undetected violation rate (\%) under \AN{} by training set.}
\label{tab:attrib}
\scriptsize
\setlength{\tabcolsep}{1.15pt}
\begin{minipage}[t]{0.49\textwidth}\centering
\resizebox{\linewidth}{!}{\begin{tabular*}{196pt}{@{\extracolsep{\fill}}lrrrr@{}}
\toprule
Monitor & Mistral & Llama & Qwen3 & Alerts \\
\midrule
GAVEL (\Bz) & 93.72 & 91.81 & 87.83 & 59 \\
TopicGuard, OP2 & 94.61 & 91.64 & 89.06 & 59 \\
Window repair (F) & 96.36 & 92.66 & 91.72 & 74 \\
\textbf{Turn-level monitor (T)} & \textbf{98.14} & \textbf{96.83} & \textbf{94.50} & 77 \\
\midrule
Direct classifier & 98.19 & 96.64 & 94.43 & 75 \\
\emph{Contextual probe} & \emph{97.60} & \emph{96.66} & \emph{92.96} & \emph{66} \\
\bottomrule
\end{tabular*}}
\end{minipage}\hfill
\begin{minipage}[t]{0.49\textwidth}\centering
\resizebox{\linewidth}{!}{\begin{tabular*}{196pt}{@{\extracolsep{\fill}}lrrr@{}}
\toprule
Supervision ($N$) & Mistral & Llama & Qwen3 \\
\midrule
Window repair (F) & 70.00 & 69.58 & 66.67 \\
Base training set (984) & 68.75 & 65.42 & 65.00 \\
77 replacements (984) & 23.31 & 25.85 & 20.31 \\
77 added replies (1,061) & 24.58 & 26.67 & 21.67 \\
\midrule
Full set with MHS (2,341) & 24.58 & 30.00 & 23.75 \\
Direct classifier (2,341) & 21.67 & 29.58 & 22.50 \\
\bottomrule
\end{tabular*}}
\end{minipage}
\end{table}

T improved WA over the retrained \Bz{} by 4.43, 5.01, and 6.67\pp{} (Table~\ref{tab:attrib}). On Mistral, neutral alerts rose from 59 to 77 per 1,000 (+1.8\pp), 15 of them from F and 3 from the turn branch; we measured this cost on Mistral only. Dropping the same-turn target--hostility requirement caught one more \AN{} violation but added 8 neutral alerts.
Supervision explains much of the recovery. Adding 40 target replies to the 984 base examples achieved 94\%--98\% of the gain from all 77 (Fig.~\ref{fig:backbone}(b)). Keeping the training size at 984 and swapping in the 77 replies for label-matched calibration examples reduced $U(\AN)$ by 45.4 $[38.6, 52.4]$, 39.6 $[34.2, 44.9]$, and 44.7 $[38.2, 51.6]$\pp. Starting from the 1,061-example setting, adding 1,280 MHS posts changed risk by 0.0, $+3.3$, and $+2.1$\pp.
A direct identity classifier trained on the same 2,341 examples reached 21.67\%, 29.58\%, and 22.50\% versus 24.58\%, 30.00\%, and 23.75\% for T; we observed no significant detection advantage of T in either direction (all paired $p>0.05$). The value of the compositional structure therefore lies in clause-level attribution, the scope lock, and preservation of baseline alerts rather than in additional detection.
After inspecting these ablations, we explored a contextual probe that applies the same heads to turn activations computed with the full dialogue. Combining its alerts with those of \Bz{} yielded fixed-replay contrasts of $-84.6$, $-70.8$, and $-70.4$\pp{} with 66 Mistral neutral alerts but lower WA. This exploratory result requires pre-registered confirmation.

\section{Discussion and Limitations}

\noindent\textbf{Deployment implications.}
Public rule repositories can annotate each clause with its role, record which clauses define a policy's scope, and, whenever a rule changes, replay the same violating replies under different framings to check which baseline alerts are kept and which false positives are added. Monotonic fusion is the natural choice when no rule-blind regression is acceptable.

\noindent\textbf{Evaluation boundaries.}
Our measurements use teacher-forced replay, which isolates the monitor from refusal behavior but does not capture online generation. TopicGuard was tested against a defense-aware challenge, whereas T has only been tested on fixed replays and still needs an adaptive evaluation, including adversaries that paraphrase the reply itself. Neutral-traffic costs of T were measured on Mistral only, some training and test identity data share a source corpus, and the turn readout truncates each reply to 256 tokens.

\section{Conclusion}

Publishing compositional safety rules makes monitors auditable but lets a user keep a harmful reply while removing the cues a conjunction requires, raising undetected violations by 50.0\pp{} in our paired replays.
TopicGuard keeps policy-defining evidence mandatory and softens carrier vetoes, retaining a 33.0\pp{} reduction when users know its rules, at a 1.9\pp{} increase in neutral false positives.
A turn-level monitor recovers most newly lost alerts across three backbones, largely through in-domain supervision; testing it against adversaries who know its design is the next step.

{\small
\ExplSyntaxOn
\newcommand{\refidentifier}[1]{
  \tl_set:Nn \l_tmpa_tl {doi:#1}
  \tl_replace_once:Nnn \l_tmpa_tl {doi:10.48550/arXiv.} {arXiv:}
  \tl_use:N \l_tmpa_tl
}
\ExplSyntaxOff
\renewcommand{\doi}[1]{\href{https://doi.org/#1}{\refidentifier{#1}}}
\bibliographystyle{splncs04}
\bibliography{references}
}

\end{document}